\documentclass[letterpaper, 10 pt, conference]{ieeeconf}  

\IEEEoverridecommandlockouts                              

\usepackage{amsmath} 
\usepackage{amssymb}  

\usepackage{mathtools}
\usepackage{dsfont}
\usepackage[dvipsnames]{xcolor} 
\usepackage{accents}
\usepackage{aligned-overset}
\usepackage{flushend}
\usepackage{bbm}
\usepackage{empheq}

\usepackage{cite}

\usepackage{eso-pic}

\newif\ifarxiv
\arxivtrue

\newcommand{\ieeecopyrightnotice}{%
  \textcopyright\,2026 IEEE. Personal use of this material is permitted.
  Permission from IEEE must be obtained for all other uses, in any current
  or future media, including reprinting/republishing this material for
  advertising or promotional purposes, creating new collective works, for
  resale or redistribution to servers or lists, or reuse of any copyrighted
  component of this work in other works.}

\ifarxiv
  \AddToShipoutPictureFG*{
    \AtPageLowerLeft{%
      \put(\LenToUnit{0.5\paperwidth},\LenToUnit{6mm}){%
        \makebox[0pt][c]{%
          \parbox[b]{\textwidth}{\scriptsize\centering\ieeecopyrightnotice}}}}}
\fi

\makeatletter
\def\@begintheorem#1#2{\par\vspace{0.2\baselineskip}\noindent\textbf{#1~#2 } \itshape}
\def\@opargbegintheorem#1#2#3{\par\vspace{0.2\baselineskip}\noindent\textbf{#1~#2~(#3):} \itshape}
\def\@endtheorem{\par\vspace{0.0\baselineskip}} 
\makeatother

\newenvironment{problem*}[1][]%
  {\par\vspace{0.2\baselineskip}\noindent\textbf{Problem\ifx&#1&\else~(#1):\fi} \itshape}%
  {\par\vspace{0.0\baselineskip}}



\newtheorem{thm}{\bf Theorem} 

\newtheorem{cor}{\bf Corollary}
\newtheorem{rem}{\bf Remark}
\newtheorem{problem}{\bf Problem}

\newtheorem{definition}{\bf Definition}

\newcommand{\R}{\mathbb{R}}

\newcommand{\Z}{\mathbb{Z}}

\newcommand{\del}{\textnormal{d}}

\newcommand{\xc}{x_c}
\newcommand{\ui}[1]{\mathcal{I}^{#1}}
\newcommand{\xcd}[1]{#1 x_c}
\newcommand{\xref}[1]{#1 x_\mathrm{ref}}

\newif\ifshowchanges
\showchangestrue      

\title{\LARGE \bf
Stability Analysis of Nonlinear Spiking Control Systems
}

\author{Luke Eilers and Jean-Pascal Pfister
\thanks{This work has been supported by the Swiss National Science Foundation grant entitled ``Why spikes?'' (310030\_212247).}
\thanks{Luke Eilers is with the Graduate School for Cellular and Biomedical Sciences, University of Bern, 3012 Bern, Switzerland.}
\thanks{All authors are with the Department of Physiology, University of Bern, 3012 Bern, Switzerland.}%
\thanks{Correspondence: \{{\tt\scriptsize luke.eilers},{\tt\scriptsize jeanpascal.pfister}\}{\tt\scriptsize @unibe.ch}}
}

\begin{document}

\maketitle
\thispagestyle{empty}
\pagestyle{empty}

\begin{abstract}

This work investigates the stability of spiking control systems characterized by impulsive, event-based dynamics.
While recent stability results for linear spiking control systems view them as emulating analogue reference systems, this emulation perspective potentially overlooks the inherent advantages of spiking control that motivate its analysis.
Our contribution is twofold. First, we extend existing stability and emulation results to nonlinear spiking control systems under Lipschitz continuity assumptions. Specifically, we establish practical global stability if the analogue control system is input-to-state stable (ISS) with respect to additive inputs, and we provide a bound for the emulation error if the analogue control system is incrementally ISS.
Second, relaxing the assumptions of the naive emulation perspective, we analyse spiking control systems using analogue reference systems with modified uncontrolled dynamics 
informed by the interaction between plant dynamics and spikes.
Motivated by impulsive control for nonlinear systems with static friction, we demonstrate this novel approach through the analysis of plant dynamics with bounded displacement, formalising the advantages of spiking control for this case.

\end{abstract}

\section{Introduction}
\label{sec:intro}

Spiking control is inspired by biological systems in which neurons communicate via electrical pulses, so-called spikes, rather than analogue signals~\cite{deweerth1991simple}. To harness the presumed advantages of spiking control over analogue control, such as energy efficiency, adaptability, and robustness, rigorous analytical frameworks are needed. While most work has focused on the related topic of event-based control \cite{aranda2020bibliometric}, a framework for spiking control systems (SCSs) was developed in~\cite{sepulchre_spiking_2022}. More recently, stability guarantees for SCSs have been established by comparing them with suitable analogue control systems (ACSs) \cite{petri2025spiking, petri2025emulation, eilers2026stability}. For linear dynamics, this approach yields bounds on the state deviation between the two control systems~\cite{petri2025emulation}. Extending such results to nonlinear dynamics, where spiking control may be particularly advantageous, remains an open problem. 

We consider control systems whose control inputs consist of spikes, i.e., impulses whose timing is event-based and depends on neuronal dynamics. To the best of our knowledge, the first such system was proposed in \cite{deweerth1991simple}, where two neurons control the velocity of a scalar plant via pulses. Despite its simplicity, this system is difficult to analyse due to the interplay of spiking and analogue dynamics. It was formalised in \cite{petri2024analysis}, where sufficient conditions for practical stability were derived using the hybrid systems formalism. This approach was recently extended considerably by two approaches that analyse the SCS using a stable ACS as a reference system \cite{petri2025emulation,petri2025spiking,eilers2026stability}.

In \cite{petri2025spiking}, spiking systems are interpreted as disturbed ACSs with analogue and spiking disturbance components. This motivates the notion of integral spiking-input-to-state stability, which is used to establish practical stability for linear dynamics. An equivalent interpretation views the spiking controller as emulating an analogue controller, yielding emulation error bounds that depend on the spike amplitudes and can be made arbitrarily small~\cite{petri2025emulation}. In \cite{eilers2026stability}, an auxiliary analogue variable is constructed by combining the state with a projection of the neurons' membrane potentials onto the state space. This yields a disturbed ACS with purely analogue disturbances, enabling standard stability tools without input-to-state stability (ISS) notions with spiking input. Practical stability of the SCS then follows directly from that of the auxiliary system. This approach extends to multivariable plants with multiple neurons with leakage and can be adapted to nonlinear dynamics via a tailored ISS notion for analogue input signals. A machine learning approach was presented in \cite{aguiar2024learning}, where recurrent neural networks learn spiking dynamics from data, but without theoretical guarantees.

Although the advantages of spiking control are often cited, quantitative analyses remain limited. For the controller in~\cite{deweerth1991simple}, advantages over conventional control were reported for slow target speeds and plants with friction. This reflects a known advantage of impulsive control~\cite{armstrong1994survey}, which can reliably overcome strong static friction, unlike analogue control, to avoid stick-slip and hunting behaviour. Such highly nonlinear dynamics, however, lie outside the scope of existing approaches, which mainly address linear systems.

The remainder of the paper is organised as follows. Section~\ref{sec:prelim} introduces the notation, definitions, and formalises SCSs. Section~\ref{sec:prob_formulation} presents the problem formulation and an extension of the emulation-based analysis 
by considering modified reference systems.
In Section~\ref{sec:stability}, we show novel emulation-based stability results and emulation error bounds. First, we use existing results to bound the emulation error of linear SCSs. Second, for nonlinear SCSs, we show that a previously derived non-standard ISS condition guaranteeing practical stability can be relaxed to a standard ISS condition under Lipschitz continuity assumptions, and that an incremental ISS condition yields emulation error bounds. Section~\ref{sec:comparison} presents a case study demonstrating the advantages of the extended emulation-based analysis. We prove a system's practical stability under spiking control, whereas the naive analysis fails as analogue control does not easily stabilise the plant. Section~\ref{sec:conclusion} concludes the paper.


\section{Preliminaries}
\label{sec:prelim}

\subsection{Notation}
We denote by $\R_{\geq 0}$ the non-negative real numbers, by $\mathcal{I} \coloneqq [0,1]{}$ the unit interval, and by $\mathbf{1}_n \in \R^n$ the vector of ones. The Euclidean norm of a vector $x\in \R^n$ is denoted by $\lVert x \rVert$ and the spectral norm of a matrix $A \in \R^{n\times m}$ by $\lVert A\rVert$. We denote by $A^\intercal \in \R^{m\times n}$ the transpose of the matrix $A$, and by $I$ the identity matrix. For $a_1,\dots,a_n \in \R$, $\mathrm{diag}(a_1,\dots,a_n) \in \R^{n\times n}$ denotes the diagonal matrix with entries $\mathrm{diag}(a_1,\dots,a_n)_{ii} = a_i$ for all $i = 1,\dots,n$. We write $A \succ 0$ ($A \succeq 0$) if the matrix $A$ is symmetric positive (semi-)definite. We denote by $\eta_\mathrm{min}(A)$ and $\eta_\mathrm{max}(A)$ the smallest and the largest eigenvalue of $A$, respectively. The condition number of a matrix $A \succ 0$ is denoted by $\kappa(A) \coloneqq \eta_\mathrm{max}(A) /\eta_\mathrm{min}(A)$. We say that a matrix $A$ is Hurwitz if $\mathrm{Re(\eta_i)<0}$ for all eigenvalues $\eta_i$ of $A$. We denote by $\delta(t)$ the Dirac delta function. 

We denote by $\mathcal{M}_D$ all measurable, locally essentially bounded functions of time that take values in a closed set $D \subseteq \R^n$. For a function $d \in \mathcal{M}_{D}$, we denote the supremum norm by $\lVert d \rVert_\infty = \sup_{t \geq 0} \lVert d(t) \rVert$.
The solution to a dynamical system of the form $\dot y(t) = h(y(t)) + d(t)$ with $d \in \mathcal{M}_D$ and initial condition $y(0)=y_0$ is denoted by $y(t,y_0,d)$. We say that a continuous function $\alpha \colon [0,a) \to [0,\infty)$ is of class $\mathcal{K}$ if it is strictly increasing and $\alpha(0)=0$. We say that a function $\alpha$ of class $\mathcal{K}$ is of class $\mathcal{K}_\infty$ if $a = \infty$ and $\lim_{r \to \infty} \alpha(r) = \infty$. We say that a function $\beta \colon [0,\infty)\times [0,\infty) \to [0, \infty)$ is of class $\mathcal{KL}$ if for any $t \geq 0$ the mapping $r \mapsto \beta(r,t)$ is of class $\mathcal{K}$, and for any $r \geq 0$ the mapping $t \mapsto \beta(r,t)$ is decreasing and $\lim_{t \to \infty} \beta(r,t) = 0$.

\subsection{Definitions}

\begin{definition}[Practical global asymptotic stability]
    Let $\dot y(t) = h(y(t))$, $y(t) \in \R^n$, be a dynamical system with $h(0)=0$. We say that the system is practically globally asymptotically stable (pGAS) if there exists a  function $\beta$ of class $\mathcal{KL}$ and a constant $C\geq0$ such that
    \begin{equation}
        \lVert y(t,y_0) \rVert \leq \beta(\lVert y_0 \rVert,t)+C \quad \text{for all } t \geq0 , \,y_0 \in \R^n.
    \end{equation}
    It holds that $\limsup_{t\to\infty} \lVert y(t)\rVert \leq C$ and we call $C$ the ultimate bound. If $C = 0$, we also say that the system is globally asymptotically stable (GAS), see \cite{Sontag2008Input}.
\end{definition}
This definition is a special case of the original definition of input-to-state practical stability (ISpS) for zero input \cite{jiang1994small}.

\begin{definition}[Input-to-state stability \cite{Sontag2008Input,angeli_lyapunov_2002}]
\label{def:ISS}
    Let 
    \begin{equation}
        \dot y(t) = h(y(t))+d(t), \quad y(t) \in \R^n, \label{eq:y_ACS}
    \end{equation}
    be a dynamical system with $h(0)=0$ and input signal $d \in \mathcal{M}_{\R^n}$. We say that the system is
    \begin{enumerate}
        \item input-to-state stable (ISS) if there exist some $\beta \in \mathcal{KL}$ and $\gamma \in \mathcal{K}_\infty$ such that it holds for all $y_0 \in \R^n$, $d \in \mathcal{M}_{\R^n}$, and $t \geq 0$ that
        \begin{equation}
            \lVert y(t,y_0,d) \rVert \leq \beta(\lVert y_0 \rVert,t) + \gamma(\lVert d \rVert_\infty).
            \label{eq:ISS_1}
        \end{equation}
        \item incrementally input-to-state stable ($\delta$-ISS) if there exist some $\beta \in \mathcal{KL}$ and $\gamma \in \mathcal{K}_\infty$ such that for all $y_0,y_0' \in \R^n$, all $d,d' \in \mathcal{M}_{\R^n}$, and all $t \geq 0$ it holds that
        \begin{align}
            &\lVert y(t,y_0,d) - y(t,y_0',d') \rVert \notag \\
            \leq &\beta(\lVert y_0 - y_0' \rVert,t) + \gamma(\lVert d-d'\rVert_\infty) .
            \label{eq:ISS_2}
        \end{align}
    \end{enumerate}
\end{definition}
We see that any $\delta$-ISS system is ISS by considering $y_0'=0$, $d'=0$. The converse is false \cite[Counter-Example 1]{angeli_lyapunov_2002}.

\subsection{Spiking control systems}

We consider a class of spiking control systems where control-affine plant dynamics are coupled with a population of $N$ spiking neuronal units. The system is governed by:
\begin{subequations}\label{eq:dyn_general}
\begin{empheq}[left=\empheqlbrace]{align}
    \dot x(t) &= f(x(t)) + Bs(t),
        \label{eq:dyn_general_a}\\
    s_i(t) &= \delta_{z_i(t)=\theta_i}
        \quad \text{for } i\in\{1,\dots,N\},
        \label{eq:dyn_general_b}\\
    \dot z(t) &= -\Lambda z(t) + g(x(t)) - \Theta s(t),
        \quad z(0)=0,
        \label{eq:dyn_general_c}
\end{empheq}
\end{subequations}
where $x(t) \in \R^K$, $K\geq 1$, is the plant state, which we will refer to as the state, $s(t)$ is the vector of spike trains, and $z(t) \in \R^N$ is the vector of neuronal variables.

The plant dynamics are given by \eqref{eq:dyn_general_a}, where the linear or nonlinear drift function $f \colon \R^K \to \R^K$ with  $f(0)=0$ defines the uncontrolled dynamics. The input matrix $B \in \R^{K \times N}$ maps the vector of spike trains $s(t)$ to the state space. Each spike train is a sum of Dirac delta functions, $s_i(t) = \sum_j \delta(t-t_j^i)$. The spiking, i.e., impulsive, control input is given by $Bs(t)$. Hence, the state jumps by $B_i$, the $i$-th column of $B$, at all event times $t_j^i$. Assuming right-continuity of $x(t)$, this can be written as $x(t) = \lim_{s \uparrow t} x(s) + B_i$, where $t=t_j^i$. The objective of the control input is to stabilise the state $x(t)$ and drive it towards the equilibrium $x=0$.

The spike generation is described by \eqref{eq:dyn_general_b}. The $i$-th neuronal unit generates an event at time $t_j^i$ if its neural variable $z_i(t)$ reaches the threshold $\theta_i>0$, $z_i(t_j^i) =\theta_i$. For compact notation, we use the diagonal matrix $\Theta = \mathrm{diag}(\theta_1,\dots,\theta_N) \in \R_{>0}^{N\times N}$, which we call the reset matrix.

The dynamics of the neuronal variables $z(t)$ are given by \eqref{eq:dyn_general_c}, and are inspired by the leaky integrate-and-fire neuron model \cite{gerstner2002spiking}. Here, the dynamics are presented in vector notation. The leakage is realised by the diagonal matrix $\Lambda = \mathrm{diag}(\lambda_1,\dots,\lambda_N)  \in \R_{\geq 0}^{N \times N}$, which we call the leakage matrix. The leakage constants $\lambda_i$ on the diagonal are non-negative. The input $g(x)$, integrated into the neuronal variables, is state-dependent and non-negative. 
The input function $g$ is hence a mapping $g \colon \R^K \to \R^N_{\geq 0}$.
Upon reaching its threshold, each neuronal variable is reset to zero due to the term $-\Theta s(t)$, such that $z_i(t)\in [0,\theta_i]$. Hence, the neuronal variables can be thought of as membrane potentials.

\section{Problem statement}
\label{sec:prob_formulation}

We are interested in the stability of spiking control systems. Since these systems can generally always undergo another jump, only practical stability is achievable, where the ultimate bound depends on the possible jumps $B_i$, $i \in \{1,\dots,N\}$. We formalise this as follows:

\begin{problem}[Stability of spiking control systems]
\label{prob:stability}
    For SCSs as in \eqref{eq:dyn_general} with drift function $f$, input matrix $B$, input function $g$, reset matrix $\Theta$, and leakage matrix $\Lambda$, provide sufficient conditions on these parameters such that the systems are pGAS. The ultimate bound should depend on the spike sizes, e.g., have the form $\gamma(\lVert B \rVert_\mathrm{mat})$, where $\gamma \in \mathcal{K}_\infty$ and $\lVert \, \cdot \, \rVert_\mathrm{mat}$ is some matrix norm. 
\end{problem}

\begin{figure}[htbp]
\centering
{\includegraphics[width=0.87\columnwidth]{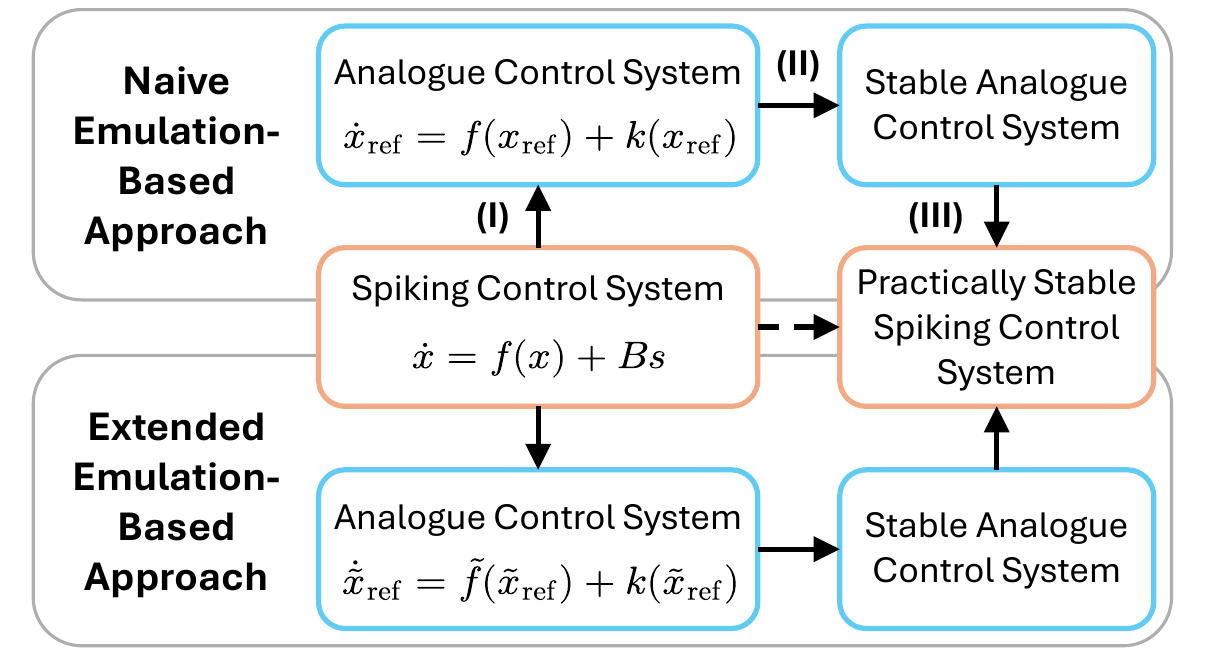}}
\caption{
Flowchart of the naive and the extended emulation-based stability analysis. ``Stable'' and ``Practically Stable'' refer to GAS and pGAS, respectively.}
\label{fig:3_proof_diagram}
\end{figure}

A direct analysis of the stability of SCSs is generally difficult due to the mix of analogue and discrete dynamics, although possible for simple systems \cite{petri2024analysis}.
Instead, the stability of SCSs can be more easily analysed by relating them to suitable ACSs \cite{petri2025emulation,petri2025spiking,eilers2026stability}. This approach proceeds in three steps that are illustrated in Fig.~\ref{fig:3_proof_diagram}. In Step (I), a reference ACS is determined. To that end, the SCS itself \cite{petri2025emulation,petri2025spiking} or an auxiliary system \cite{eilers2026stability} is written as an ACS with, potentially spiking, disturbances. The stability of the undisturbed ACS is checked in Step~(II), as only GAS systems are useful reference systems. Finally, the SCS inherits the ACS's stability in Step~(III) under additional ISS assumptions on the ACS, thereby yielding practical stability of the SCS.

In the past, it was naturally assumed that the uncontrolled dynamics of the SCS and the ACS are identical and given by $f$ (upper half in Fig. \ref{fig:3_proof_diagram}). 
We will denote the state of the undisturbed reference ACS by $\xref{}$, the dynamics of which are given by
\begin{equation}
    \xref{\dot} (t) = f(\xref{}(t)) + k(\xref{}(t)), \quad \xref{}(0)=x(0), \label{eq:ana_ref_sys}
\end{equation}
where $k$ is in general given by $k(x) \coloneqq B\Theta^{-1}g(x)$ (see Section \ref{sec:stability} and \cite{eilers2026stability}). We will call $k$ the control function. The spiking control input $Bs$ can be seen as emulating the analogue control input $k(x)$.
Indeed, the difference between the states of the spiking and the reference system, denoted by $e(t) \coloneqq x(t) - \xref{}(t)$, is bounded for stable linear systems~\cite{petri2025emulation}. This difference is called the emulation error or state deviation. This result on the boundedness of the emulation error solves the reverse problem, where a stable ACS is given, and an SCS is sought that emulates it:
\begin{problem}[Emulation of analogue control with spikes]
\label{prob:emulation}
    Given an GAS ACS as in \eqref{eq:ana_ref_sys} with drift function $f$ and control function $k$, find sufficient conditions for SCSs as in \eqref{eq:dyn_general} initialised with $x(0)=\xref{}(0)$, such that the emulation error admits a uniform bound of the form $\lVert e(t) \rVert \leq \gamma(\lVert B \rVert_\mathrm{mat})$ for all $t\geq0$, where $\gamma \in \mathcal{K}_\infty$ and $\lVert \, \cdot \, \rVert_\mathrm{mat}$ is some matrix norm.
\end{problem}
Note that the emulation error can in principle be made arbitrarily small by decreasing $\lVert B \Vert_\mathrm{mat}$. 
Solving Problem~\ref{prob:emulation} yields stability of the respective emulating SCSs in the sense of Problem~\ref{prob:stability}, using the triangle inequality.
However, stronger conditions on the ACS are in general needed to solve Problem \ref{prob:emulation} than to solve Problem \ref{prob:stability}. Specifically, in Section~\ref{sec:stability}, stability follows from an ISS condition, whereas the emulation error bound requires a $\delta$-ISS condition.

The naive emulation-based approach can only be used to show the stability of an SCS if an analogue controller exists that can be shown to stabilise the same plant. However, spiking control is most relevant when it practically stabilises a plant that is not easily stabilised by analogue control. This is the case for strongly nonlinear systems such as systems with static friction, where impulsive or spiking control is employed to avoid stick-slip or hunting behaviour \cite{deweerth1991simple,armstrong1994survey,wouw2012robust,serrano2026neuromorphic}. To analyse these systems, the emulation-based analysis needs to be extended.


We propose to relax the assumption that the SCS and the reference ACS share the same drift function $f$, and to consider a modified drift function $\tilde f$ instead (lower half in Fig.~\ref{fig:3_proof_diagram}). To distinguish the state of the resulting reference ACS from $\xref{}$, we will denote it by $\xref{\tilde}$ with dynamics
\begin{equation}
    \dot{\tilde x}_\mathrm{ref} = \tilde f(\xref{\tilde}(t)) + k(\xref{\tilde}(t)), \quad \xref{\tilde}(0) = x(0).
\end{equation}
The modified drift function allows us to account for the interactions between the plant dynamics and spikes, which may differ from the interactions between the plant dynamics and analogue control. 

For example, in~\cite{serrano2026neuromorphic}, a control signal is implemented using integral pulse-frequency modulation, i.e., spiking control, as opposed to pulse-width modulation (PWM) for the control of a direct current motor. An analysis of the static friction-dominated dynamics shows that pulses from the spiking controller lead to constant increases in motor position, while for PWM the increases are input-dependent. Hence, the effective dynamics of both control systems differ, although both controllers implement the same control signal and operate on the same plant. The implications for the control design are described, and the spiking control is validated experimentally, but no closed-loop analysis is conducted.

Opposed to the naive emulation-based approach, the drift function $\tilde f$ of the reference ACS is not prescribed by the SCS, but needs to be chosen carefully. In motion systems with static friction and idealised impulses, $\tilde f$ is simply obtained from $f$ by removing the dependence on the static friction coefficient, as any idealised impulse overcomes the static friction. This can be seen in the analysis of the Master's thesis \cite{rosito2026modelling}, where the spiking control systems of \cite{petri2025spiking,petri2025emulation,eilers2026stability} are extended by introducing kinetic and static friction in the system dynamics $f(x,u)$. Following the methodology introduced in \cite{eilers2026stability}, a corresponding ACS is derived with state dynamics without static friction, without ever explicitly choosing $\tilde f(x,u)$. The advantages of this spiking controller over analogue PD, PID, and reset PID controllers are demonstrated in simulations, but no stability guarantees are derived. In comparison, we only consider control-affine systems (see \eqref{eq:ana_ref_sys}) but provide stability guarantees.



\section{Emulation-based stability analysis}
\label{sec:stability}

We employ the method presented in \cite{eilers2026stability}, which leverages the fact that both the state and the neuronal variables have the same source of discontinuities, $s(t)$. 
If we consider the auxiliary variable $\xc(t) \coloneqq x(t) + B\Theta^{-1}z(t)$, the discontinuities cancel out:
\begin{alignat}{2}
    \xcd{\dot}(t) &= &&\dot x(t) + B\Theta^{-1} \dot z(t)   \\
    &= &&f(x(t)) + Bs(t) - B\Theta^{-1}\Lambda z(t)  \notag \\
    &&&+ B\Theta^{-1}g(x(t)) -B\Theta^{-1}\Theta s(t)   \\
    &=&& f(x(t)) + B\Theta^{-1}g(x(t)) - B\Theta^{-1}\Lambda z(t) . \label{eq:auxil_var}
\end{alignat}
The subscript ``c'' is used since $x_c$ is the continuous version of $x$. Rewriting the right-hand side of \eqref{eq:auxil_var} in terms of $\xcd{}$ and disturbances yields a reference ACS (Step (I) of Fig.~\ref{fig:3_proof_diagram}). Similar to $\xcd{}$, we will later use a continuous version of the state deviation $e$, $e_c(t) \coloneqq e(t) + \smash{B\Theta^{-1}}z(t)$. 
The term $B\Theta^{-1}z(t)$ can be understood as a projection of the neuronal units' activities onto the state space, where each jump $B_i$ that corresponds to unit $i$ is rescaled by how close the respective neuronal variable is to its threshold, $B_i z_i(t)/\theta_i$.

The practical stability of $x(t)$ can now be inferred from the practical stability of $\xc(t)$, since it holds
\begin{align}
    \lVert \xc(t) - x(t) \rVert &= \lVert B\Theta^{-1} z(t)\rVert \leq \sup_{r \in \ui{N}} \lVert Br \rVert \eqqcolon \lVert B \rVert_{\ui{N}}, \label{eq:bound_y-x}
\end{align}
where we used that $z_i(t)/\theta_i \in \mathcal{I}$ for all $i \in \{1,\dots,N\}$. This will be leveraged for Step (III) of Fig. \ref{fig:3_proof_diagram}. It is easy to verify that $\lVert \, \cdot \, \rVert_{\ui{N}}$ is a matrix norm. Similar to \eqref{eq:bound_y-x}, we have that
\begin{equation}
    \lVert e_c(t) - e(t) \Vert = \lVert B\Theta^{-1}z(t) \rVert \leq \lVert B \rVert_{\ui{N}}.
    \label{eq:bound_ec-e}
\end{equation}

In \cite[Theorem 6]{eilers2026stability}, sufficient conditions for multivariable linear SCSs to be pGAS have been derived. Since the dynamics are linear, the same proof shows that the emulation error between the SCSs and reference ACSs is bounded:

\begin{thm}[Emulation error bound for linear dynamics]
\label{thm:emu_error_lin}
    Let $x(t) \in \R^K$ be the state of an SCS as in \eqref{eq:dyn_general} with 
    drift function $f(x) = Ax$ for $A \in \R^{K \times K}$. Let $k(x) \coloneqq B\Theta^{-1}g(x)$ be linear
    \footnote{While $B\Theta^{-1}g(x)$ is assumed to be linear, $g(x)$ is not linear as it is non-negative in every component. $B\Theta^{-1}g(x)$ can still be linear, for instance by combining several rectified linear functions.}
    , i.e., $k(x)=-Mx$ for some $M \in \R^{K \times K}$, and let $\xref{}(t) \in \R^K$ be the state of the ACS \eqref{eq:ana_ref_sys} with control function $k$. If $H \coloneqq A-M$ is Hurwitz, then the emulation error is bounded and there exists a matrix $P \succ 0$ such that
    \begin{equation}
        \Vert e(t) \rVert \leq \lVert B \rVert_{\ui{N}} + 2 \sqrt{\kappa(P)}\left\lVert P\big(HB+B\Lambda \big) \right\rVert_{\ui{N}} ,
        \label{eq:thm_dev_lin_2}
    \end{equation}
    for all $t \geq 0$, where $\kappa(P)$ is the condition number of $P$.
\end{thm}

\begin{proof}
    We define $e_c(t) \coloneqq x(t) + B\Theta^{-1}z(t) - \xref{}(t)$. The dynamics of $e_c$ are then given by
    \begin{align}
        \dot e_c(t) \overset{\eqref{eq:auxil_var}}&{=} Hx(t) - B\Theta^{-1}\Lambda z(t) - H\xref{}(t) \\
        &= He_c(t) - \big(HB + B\Lambda\big)\Theta^{-1}z(t) .
    \end{align}
    Since $H$ is Hurwitz, for any matrix $Q \succ 0$ there exists a unique matrix $P \succ 0$ such that the following Lyapunov equation is satisfied (see Theorem 4.6 of \cite{khalil2002nonlinear}):
    \begin{equation}
        PH + H^\intercal P = -Q. \label{eq:thm:stability_multi_2}
    \end{equation}
    For simplicity, we choose $Q = I$, the identity matrix. We consider the Lyapunov function $V(e_c)=e_c^\intercal P e_c$, and an analysis as in the proof of \cite[Theorem 6]{eilers2026stability} yields using \eqref{eq:bound_ec-e}
    \begin{align}
        \Vert e(t) \rVert \leq & \lVert e(0) \rVert \sqrt{\kappa(P)} \cdot e^{-\eta^{-1}_\mathrm{max}(P)\cdot t/4} + \lVert B \rVert_{\ui{N}}  \notag \\
        &+ 2 \sqrt{\kappa(P)}\left\lVert P\big(HB+B\Lambda \big) \right\rVert_{\ui{N}} , 
        \label{eq:thm_dev_lin_1}
    \end{align}
    where $\eta_\mathrm{max}(P)$ is the largest eigenvalue of $P$.
    \eqref{eq:thm_dev_lin_2} follows from \eqref{eq:thm_dev_lin_1} since $e(0)=0$ for $x(0)=\xref{}(0)$.
\end{proof}

By adapting \cite[Corollary 7]{eilers2026stability}, we obtain the following simplified bound for small leakage constants:

\begin{cor}[Simplified bound for Theorem \ref{thm:emu_error_lin}]
\label{cor:emu_error_lin_simple}
    If the assumptions of Theorem \ref{thm:emu_error_lin} hold, if all leakage constants are equal, $\lambda_i=\lambda\geq 0$ for all $i \in \{1,\dots,N\}$, and if $\eta^{-1}_\mathrm{max}(P) \geq \lambda$, then it holds for all $t \geq 0$
    \begin{equation}
        \lVert e(t) \rVert \leq \left(1+\sqrt{\kappa(P)} \cdot (1+2\lVert S \rVert) \right) \lVert B \rVert_{\ui{N}},
        \label{eq:thm_dev_lin_3}
    \end{equation}
    where $S \coloneqq \frac{1}{2}\left( P(A-M) - (A-M)^\intercal P \right)$.
\end{cor}

\begin{proof}
    The proof is almost identical to the proof of \cite[Corollary 7]{eilers2026stability}, which assumed the stronger condition $\frac{1}{2\lambda}I - P \succeq 0$ that is equivalent to $\frac{1}{2\lambda} \geq \eta_\mathrm{max}(P)$. The final step in the proof is to show that $\lVert I -2\lambda P\rVert \leq 1$. The norm of $I - 2\lambda P$ is given by the largest absolute value of its eigenvalues, as the matrix is symmetric. If $\eta_i(P)$ denotes the eigenvalues of $P$, the eigenvalues of $I-2\lambda P$ are given by $1-2\lambda\eta_i(P)$, which are lower and upper bounded by $-1$ and $1$, respectively, since $1 \geq \eta_\mathrm{max}(P)\lambda$.
        \label{eq:thm_dev_lin_proof_1}
\end{proof}

Theorem \ref{thm:emu_error_lin} and Corollary \ref{cor:emu_error_lin_simple} extend the bounds on emulation errors presented in \cite{petri2025emulation} by giving explicit bounds for more general spiking controllers with many neurons, and by considering neuronal dynamics with leakage.

Next, we consider nonlinear dynamics. Since the analysis of $e(t)$ is equivalent to the analysis of $x(t)$ for linear systems only, we use the notion of (incremental) input-to-state stability. In \cite{eilers2026stability}, we have introduced a non-standard notion of ISS for the stability of nonlinear spiking control systems (see Definition 8 of \cite{eilers2026stability}). Specifically, for input signal $d_1,d_2 \in \mathcal{M}_{\R^K}$, we considered dynamical systems given by
\begin{equation}
    \dot y(t) = f\big(y(t) + d_1(t)\big) + k\big(y(t)+d_1(t)\big) + d_2(t),
\end{equation}
for Step (I) of Fig. \ref{fig:3_proof_diagram}. Here, we will instead use a simpler and more classical notion of ISS and $\delta$-ISS (Definition \ref{def:ISS}) by requiring a Lipschitz-continuity condition for the dynamics:

\begin{thm}[Stability for nonlinear dynamics]
\label{thm:nonlin}
    Let $x(t) \in \R^K$ be the state of an SCS as in \eqref{eq:dyn_general} with 
    drift function $f$. Let $k(x) \coloneqq B\Theta^{-1}g(x)$ 
    satisfy $k(0)=0$, and let $h \coloneqq f + k$ be Lipschitz continuous with Lipschitz constant $L_h$. If the dynamical system \eqref{eq:y_ACS} given by $h$ is ISS, then the SCS is pGAS, and there exist $\beta \in \mathcal{KL}$ and $\gamma \in \mathcal{K}_\infty$ such that for all $t \geq 0$
    \begin{align}
        \lVert x(t) \rVert \leq \beta(\lVert x(0) \rVert,t) 
        &+ \gamma(L_h \lVert B \rVert_{\ui{N}}
        + \lVert B\Lambda \rVert_{\ui{N}}) \notag \\ 
        &+ \lVert B \rVert_{\ui{N}}.
        \label{eq:thm_nonlin_1}
    \end{align}
\end{thm}

\begin{proof}
    By assumption, we know that the dynamical system $\dot y(t) = h(y(t)) + d(t)$, $d \in \mathcal{M}_{\R^K}$, is ISS. We denote solutions to this system with initial condition $y(0)=y_0$ by $y(t,y_0,d)$. We consider $\xcd{}(t) \coloneqq x(t) + B\Theta^{-1}z(t)$,
    \begin{align}
        &\xcd{\dot} (t) \overset{\eqref{eq:auxil_var}}{=} f(x(t)) + B\Theta^{-1}g(x(t)) - B\Theta^{-1}\Lambda z(t) \\
        = &h(\xcd{}(t)) + \big(h(x(t)) - h(\xcd{}(t))\big) - B\Lambda\Theta^{-1} z(t),
        \label{eq:thm_nonlin_proof_1}
    \end{align}
    where we used that $\Theta^{-1}\Lambda = \Lambda \Theta^{-1}$ in the last line. Hence, we can write $x_c(t) = y(t,x(0),d)$ for $d(t) \coloneqq h(x(t))-h(x_c(t))-B\Lambda \Theta^{-1}z(t)$, which constitutes Step (I). It follows from the ISS assumption that the undisturbed system is GAS (Step (II)). For Step (III), we bound $\lVert -B\Lambda \Theta^{-1}z(t)\rVert \leq \lVert B \Lambda \rVert_{\ui{N}}$ for all $t \geq 0$ as in \eqref{eq:bound_y-x}. Similarly, for all $t \geq 0$, we use the Lipschitz continuity of $h$ to obtain
    \begin{equation}
        \lVert h(x(t)) - h(\xcd{}(t)) \rVert \leq L_h \rVert B\Theta^{-1}z(t) \rVert \overset{\eqref{eq:bound_y-x}}{\leq} L_h \lVert B \rVert_{\ui{N}}. 
    \end{equation}
    Thus, it holds $\lVert d \rVert_\infty \leq L_h \lVert B \rVert_{\ui{N}} + \lVert B\Lambda \rVert_{\ui{N}}$, and there exist $\beta \in \mathcal{KL}$ and $\gamma \in \mathcal{K}_\infty$ such that
    \begin{equation}
        \lVert \xcd{}(t) \rVert \overset{\eqref{eq:ISS_1}}{\leq} \beta(\lVert \xcd{}(0) \rVert, t) + \gamma(L_h \lVert B \rVert_{\ui{N}} + \lVert B \Lambda \rVert_{\ui{N}}).
    \end{equation}
    Finally, \eqref{eq:thm_nonlin_1} follows from $x(0)=\xcd{}(0)$ and \eqref{eq:bound_y-x}.
\end{proof}

\begin{cor}[Emulation error bound for nonlinear dynamics]
\label{cor:nonlin}
    Let the assumptions of Theorem \ref{thm:nonlin} hold and let $\xref{}(t) \in \R^K$ be the state of the reference ACS \eqref{eq:ana_ref_sys} with control function $k(x) = B\Theta^{-1}g(x)$. If the dynamical system \eqref{eq:y_ACS} given by $h$ is $\delta$-ISS, thenthe emulation error is bounded, and there exists $\gamma \in \mathcal{K}_\infty$ such that for all $t \geq 0$
    \begin{equation}
        \lVert e(t) \rVert \leq \gamma(L_h \cdot \lVert B \rVert_{\ui{N}} + \lVert B\Lambda \rVert_{\ui{N}}) + \lVert B \rVert_{\ui{N}}. \label{eq:cor_nonlin_2}
    \end{equation}
\end{cor}
\begin{proof}
    As in the proof of Theorem \ref{thm:nonlin}, it holds $x_c(t) = y(t,x(0),d)$, and we also have $\xref{}(t)=y(t,\xref{}(0),0)$. Since the reference system is $\delta$-ISS, there exist $\beta \in \mathcal{KL}$ and $\gamma \in \mathcal{K}_\infty$ such that
    \begin{align}
        \lVert e_c(t) \rVert 
        &= \lVert y(t,x(0),d) - y(t,\xref{}(0),0) \rVert \\
        \overset{\eqref{eq:ISS_2}}&{\leq} \beta(\lVert e(0) \rVert,t) + \gamma(\lVert d \rVert_\infty).
    \end{align}
    Using the same bound for $\lVert d\rVert_\infty$ as before and \eqref{eq:bound_ec-e} yields \begin{equation}
        \lVert e(t) \rVert \leq \beta(\lVert e(0) \rVert,t) + \gamma(L_h  \lVert B \rVert_{\ui{N}} + \lVert B\Lambda \rVert_{\ui{N}}) + \lVert B \rVert_{\ui{N}}.
        \label{eq:cor_nonlin_1}
    \end{equation}
    Finally, $x(0) = \xref{}(0)$ implies \eqref{eq:cor_nonlin_2}.
\end{proof}

Theorem \ref{thm:nonlin} and Corollary \ref{cor:nonlin} yield solutions to Problem~\ref{prob:stability} and Problem~\ref{prob:emulation}. They extend the stability results of \cite{petri2024analysis,petri2025spiking,eilers2026stability}, and the bounds on emulation errors of \cite{petri2025emulation} to nonlinear systems while using a standard definition of (incremental) input-to-state stability for the nonlinear reference ACS. Compared to \cite{petri2025spiking,petri2025emulation}, the SCSs may also have more complicated neuronal dynamics with leakage.

\addtolength{\textheight}{-0.2cm}   

\section{Extended emulation-based stability analysis}
\label{sec:comparison}


We will now contrast the naive emulation-based approach presented in the previous section with the extended emulation-based approach introduced in Section~\ref{sec:prob_formulation}. To that end, we conduct a case study of a class of SCSs inspired by the plant dynamics with static friction in \cite{deweerth1991simple}. Our analysis should be understood as a proof-of-concept rather than an analysis of a specific physical system. Since the dynamics of static friction cannot be written in the control-affine form of \eqref{eq:ana_ref_sys}, we consider different dynamics.  Specifically, we assume that the state stays within a ball of radius $\nu>0$ from the initial state under the uncontrolled dynamics given by $f$. We formalise this as follows:

\begin{definition}[Bounded displacement]
    Let $\dot y(t) = f(y(t))$, $y(t) \in \R^n$, be a dynamical system. We say that the drift function $f$ has bounded displacement $\nu > 0$, if it holds
    \begin{equation}
        \lVert y(t,y_0) - y_0 \rVert \leq \nu \quad \text{for all }y_0 \in \R^n, \, t \geq 0 \,.
    \end{equation}
\end{definition}

Besides this, we make no assumptions on $f$. If we consider linear spiking control, i.e., $B\Theta^{-1}g(x) = -Mx$ with $M \succ 0$, and follow the emulation-based approach of Theorem~\ref{thm:nonlin}, we obtain a reference ACS given by $\xref{\dot} = f(\xref{}) - M\xref{}$. Without additional assumptions on $f$, the system is generally not GAS, and Step (II) of the emulation-based approach fails. Moreover, even constructing a simple analogue control function $k$ that stabilises the plant is difficult without knowing $f$ explicitly.

In contrast, we can show that the SCS is practically stable under mild assumptions on $M$ by using a modified reference ACS. Heuristically, we know that the state changes by at most $\nu$ after every spike, and hence, the plant is stabilisable if the effect of each spike dominates the bounded displacement~$\nu$. If we treat $f(x)$ as a disturbance, this yields the reference ACS with dynamics $\dot{\tilde x}_\mathrm{ref} = -M \xref{\tilde}$. For space reasons, we only present the full statement and proof for $K=1$:

\begin{thm}[Stability of spiking control systems for drift functions with bounded displacement]
\label{thm:bounded_displacement}
    Let $x(t) \in \R$ be the state of an SCS as in \eqref{eq:dyn_general} with leakage matrix $\Lambda = \lambda I$, $\lambda \geq 0$, and drift function $f$ with bounded displacement $\nu > 0$. Let $k(x) \coloneqq B\Theta^{-1}g(x)$ be linear, i.e., $k(x) = -bx$ for some $b \in \R$. Further, assume that there exists $a > 0$ such that $\mathbf{1}_N^\intercal \Theta^{-1}g(x) \leq a | x |$ for all $x \in \R$. If $b > a\nu$, then it holds
    \begin{equation}
        |x(t)| \leq |x(0)| \cdot e^{(\nu a -b)t} + \left(\frac{b + |d|}{b-\nu a} \right) \lVert B \rVert_{\mathcal{I}^N} + \frac{\nu(N+1) b}{b - \nu a}, \label{eq:thm_scal_1}
    \end{equation}
    for all $t\geq 0$, with $d\coloneqq b-\lambda$.
\end{thm}

\begin{proof}
    For $\xcd{}(t) \coloneqq x(t) + B\Theta^{-1}z(t)$, we have
    \begin{align}
        \xcd{\dot}(t) \overset{\eqref{eq:auxil_var}}&{=} f(x(t)) - b x(t) - \lambda B\Theta^{-1} z(t) \\
        &= - b x_c(t) + f(x(t))  + (b-\lambda)B\Theta^{-1}z(t). \label{eq:thm_scal_proof_0}
    \end{align}
    We choose the reference ACS given by $\xref{\dot}(t) = -b \,\xref{}(t)$ for Step (I), meaning that $\tilde f = 0$, and that we treat the last two terms of \eqref{eq:thm_scal_proof_0} as disturbances. This is possible since $z(t)$ is bounded and since the integral over $f(x(t))$ is bounded due to $f$ having bounded displacement. Clearly, the undisturbed system is stable (Step (II)). We will denote $d \coloneqq b-\lambda$. This yields
    \begin{align}
        \xcd{}(t) = e^{-bt} \xcd{}(0) &+ \underbrace{\int_0^t e^{-b(t-r)}  d B \Theta^{-1}z(r)  \,\del r}_{ \eqqcolon D_1} \label{eq:thm_scal_proof_1} \\
        &+\underbrace{\int_0^t e^{-b(t-r)} f(x(r))  \,\del r}_{\eqqcolon D_2}.
        \label{eq:thm_scal_proof_2}
    \end{align}
    We obtain $|D_1| \leq |d|\cdot \lVert B \rVert_{\mathcal{I}^N}/b$ from \eqref{eq:bound_y-x}. To bound $|D_2|$, we define $G_t(r) \coloneqq -\int_r^t f(x(\tau))\,\del \tau$, and apply integration by parts to obtain
    \begin{align}
        &|D_2| = \bigg| -e^{-bt} \cdot G_t(0) - \int_0^t b \, e^{-b(t-r)} G_t(r) \,\del r \bigg| \\
        \leq &e^{-b t} \cdot | G_t(0) | + \int_0^t b \, e^{-b (t-r)} | G_t(r) | \,\del r \eqqcolon D_2' \label{eq:thm_scal_proof_3}
    \end{align}
    For any $r \leq t$, $| \int_r^t f(x(\tau))\,\del \tau | = | G_t(r)|$ is bounded by an initial displacement plus the possible displacements after each spike, since $f$ is of bounded displacement $\nu > 0$:
    \begin{align}
        &| G_t(r) | \leq \nu + \nu \int_r^t \mathbf{1}_N^\intercal s(\tau) \,\del \tau  \\
        \overset{\eqref{eq:dyn_general_c}}{\leq} &\nu 
        + \nu \, \mathbf{1}_N^\intercal \Theta^{-1} z(r) 
        + \nu \int_r^t \mathbf{1}_N^\intercal \Theta^{-1}g(x(\tau)) \,\del \tau  \\
        \leq &\nu (N+1) + \nu a \int_r^t | x(\tau) | \,\del \tau \label{eq:thm_scal_proof_3_1} \\
        \overset{\eqref{eq:bound_y-x}}{\leq} &\nu_N + \nu a \int_r^t \left(| \xcd{}(\tau) | + \lVert B \rVert_{\mathcal{I}^N} \right) \,\del \tau  \eqqcolon F_t(r), \label{eq:thm_scal_proof_4}
    \end{align}
    where $\nu_N \coloneqq \nu(N+1)$, and we used the assumption on $\mathbf{1}_N^\intercal \Theta^{-1}g(x)$ for \eqref{eq:thm_scal_proof_3_1}. Using integration by parts, it follows
    \begin{align}
        &D_2' \overset{\eqref{eq:thm_scal_proof_4}}{\leq} e^{-bt} \cdot F_t(0) + \int_0^t b\,e^{-b(t-r)} F_t(r) \,\del r \\
        = &F_t(t) - \int_0^t e^{-b(t-r)} F'_t(r) \,\del r \\
        \leq &\nu_N + \frac{\nu a \lVert B \rVert_{\mathcal{I}^N}}{b} + \nu a \int_0^t e^{-b(t-r)} |\xcd{}(r)| \,\del r.
    \end{align}
    We derived bounds for $|D_1|$ and $|D_2|$ in \eqref{eq:thm_scal_proof_2}, and with $C \coloneqq \nu_N + (\nu a + |d|) \cdot \lVert B \rVert_{\mathcal{I}^N}/b$ and $\alpha \coloneqq \nu a$ this shows
    \begin{equation}
        |\xcd{}(t) | \leq e^{-bt} |\xcd{}(0)| + C + \alpha \int_0^t e^{-b(t-r)}|x_c(r)| \,\del r \,.
    \end{equation}
    We define $h(r) \coloneqq e^{br}|\xcd{}(r)|$, which yields
    \begin{equation}
        h(t) \leq h(0) + C e^{bt} + \alpha \int_0^t h(r) \,\del r \, .
    \end{equation}
    The Grönwall-Bellman inequality \cite[Lemma A.1]{khalil2002nonlinear} implies
    \begin{align}
        h(t) &\leq h(0) + C e^{bt} + \int_0^t \alpha e^{\alpha (t-r)} \left(h(0) + C e^{br} \right) \del r \\
        &\leq h(0) e^{\alpha t} + \frac{C b}{b-\alpha} e^{bt},
    \end{align}
    which finally yields \eqref{eq:thm_scal_1} by multiplying $e^{-bt}$ on both sides, and using $\alpha = \nu a$, $|x(0)| = |\xcd{}(0)| = |h(0)|$, and
    \begin{equation}
        \frac{Cb}{b-\alpha} + \lVert B \rVert_{\mathcal{I}^N} = \left(\frac{b + |d|}{b-\nu a} \right) \lVert B \rVert_{\mathcal{I}^N} + \frac{\nu(N+1) b}{b - \nu a}.
    \end{equation}
\end{proof}

By treating $f(x)$ as a disturbance, we obtained a bound that is independent of the exact values of $f(x)$, for the price of being very conservative.

This theorem can be generalised to the multivariable case, $K>1$, by assuming $B\Theta^{-1}g(x) = -Mx$ with $M \succ 0$. In ``$b > a\nu$'' and \eqref{eq:thm_scal_1}, $b$, $\nu$, and $|d|$ are then replaced by $\eta_\mathrm{min}(M)$, $\nu \kappa(M)$, and $\lVert M - \lambda I \lVert$, respectively, where $\eta_\mathrm{min}(M)$ denotes the smallest eigenvalue of $M$ and $\kappa(M)$ denotes the condition number of $M$.

\begin{rem}[Practical limitations]
    In the analysis above, we assumed idealised impulses that lead to jumps in the plant state $x(t)$ irrespective of the drift function $f$. For a mechanical system with friction, however, any impulsive control is realised by pulses of high but finite amplitudes and short temporal lengths. These pulses can only be modelled by idealised impulses if the amplitude of all pulses dominates the maximal amplitude of the drift function $f$.
\end{rem}

\begin{figure}[hbtp]
    \vspace{2.5mm}
    \centering
    \includegraphics[width=1.\linewidth]{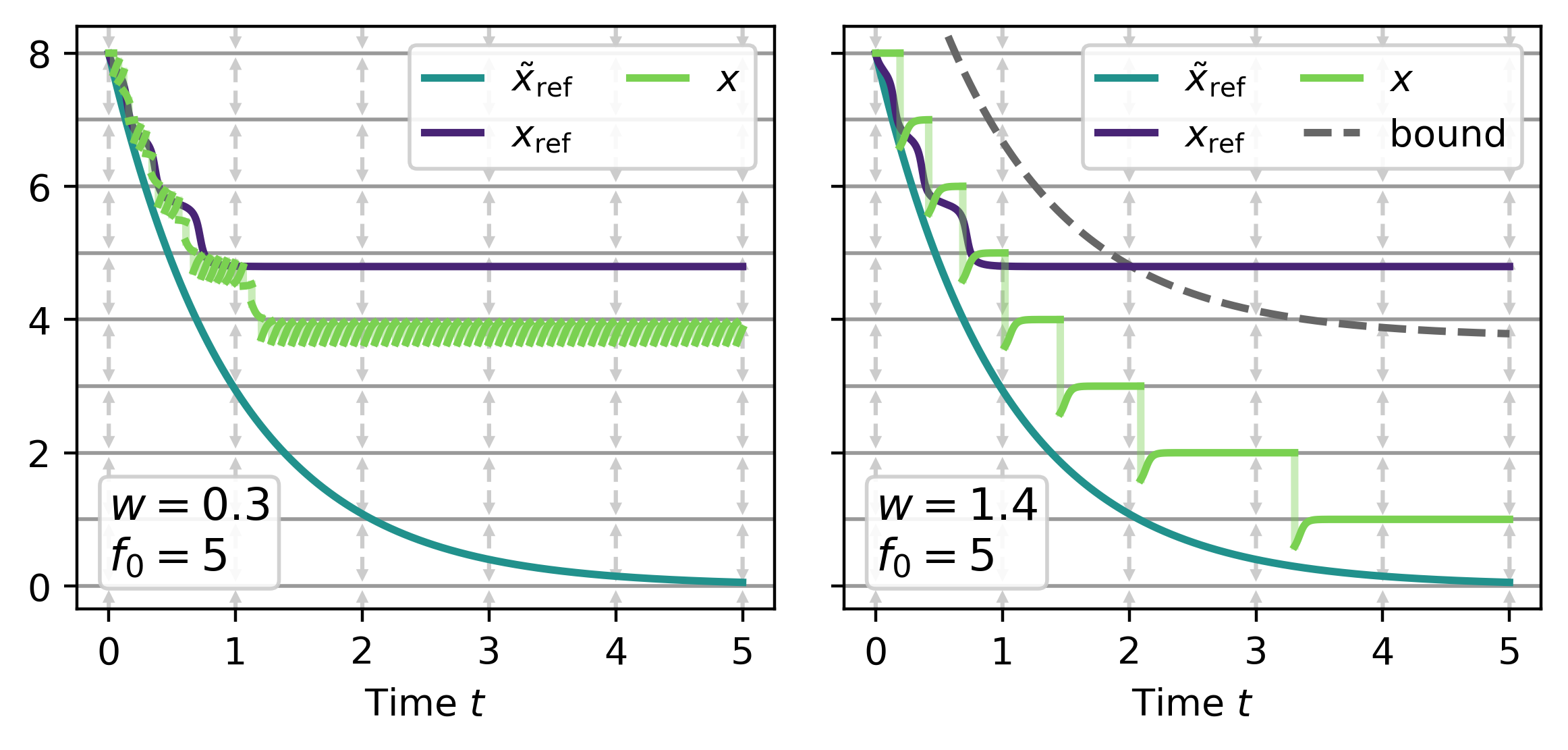}
    \caption{
    For a spiking control system (green) with bounded displacement (attractor point dynamics, coloured grey), the appropriate reference system is given by $\xref{}$ (purple) if the spikes are small ($w<\nu$, left), and is given by $\xref{\tilde}$ (cyan) if the spikes are large ($w>\nu$, right). In the second case, the bound \eqref{eq:thm_scal_1} can be computed (dashed). We plot an improved bound, using in \eqref{eq:thm_scal_proof_3_1} that $z_1(t)=0$ or $z_2(t)=0$ for all $t \geq 0$.}
    \label{fig:trajectories}
\end{figure}

To illustrate Theorem \ref{thm:bounded_displacement}, we consider equidistant attractor points given by the drift function $f(x) = -f_0 \sin(\pi x/\nu)$, with $f_0 \geq 0$, $\nu>0$. The attractor points are hence at positions $2k\nu$, $k\in\Z$, and the state $x$ is attracted to the nearest attractor point. As shown in Fig.~\ref{fig:trajectories} for $f_0=5$ and $\nu=0.5$, the drift function is of bounded displacement $\nu$. The spiking control is given by two neurons, $B = [-w,w]$ with spike amplitude $w>0$, reset matrix $\Theta = wI$, input function $g(x)=[\max(x,0), \max(-x,0)]$, and leakage matrix $I$, such that $k(x) \coloneqq B\Theta^{-1}g(x) = -x$. This yields $b=1$, $d=0$, and $a = 1/w$.
The left panel of Fig.~\ref{fig:trajectories} shows that $x(t)$ is better approximated by the naive emulation-based reference system, $\xref{\dot} = f(\xref{})-\xref{}$, since spikes are small, i.e., $w=0.3$, and $w<\nu$. Both systems are strongly affected by the attractor forces.
In the right panel of Fig.~\ref{fig:trajectories} with $w=1.4$, the spikes overcome the attractors, and $x(t)$ is better approximated by the GAS modified reference system, $\dot{\tilde x}_\mathrm{ref} =-\xref{\tilde}$. Further, Theorem~\ref{thm:bounded_displacement} applies since $w > \nu$, and the state $x(t)$ is indeed bounded by \eqref{eq:thm_scal_1}.

To the best of our knowledge, this is the first stability guarantee of a spiking control system with nonlinear dynamics, in particular where the explicit dynamics are unknown. Stability guarantees of motion systems with uncertain friction were derived in \cite{wouw2012robust}. In contrast to our work, the control consisted of a mixture of analogue control and adjustable impulses. Here, a finite number of fixed impulses is considered, which are triggered by neuronal dynamics.

\section{Conclusion}
\label{sec:conclusion}

We have analysed the stability of nonlinear spiking control systems by comparing them to ISS analogue reference systems. The SCSs can be viewed as emulating the reference ACSs, and we showed emulation error bounds if the reference ACSs are $\delta$-ISS and satisfy a Lipschitz assumption. 

In a second step, we considered plants with a bounded displacement property that are stabilised by linear spiking control. We demonstrate that these SCSs can be better analysed by extending the emulation perspective and using a modified reference ACS. The same reasoning could be applied to formalise the advantage of spiking control over analogue control for friction-based systems, as presented in \cite{deweerth1991simple,rosito2026modelling}, although these systems do not have the control-affine form assumed in \eqref{eq:dyn_general}. In this case, the drift function of the reference ACS should neglect static friction, since any impulse or spike overcomes it.

An interesting next step for the comparison of spiking control and analogue control would be to introduce control costs. For event-based control, where sampling is event-based rather than periodic, the sampling frequency is used as a metric to compare event-based with periodic sampling~\cite{astrom2002comparison,antunes2016consistent}. Finding a similar metric for spiking and analogue control is challenging but necessary to enable a fair comparison.





\section*{Acknowledgement}

We thank Maurice Heemels, Elena Petri, and Ward Klip for insightful discussions.


\bibliographystyle{IEEEtran}
\bibliography{IEEEabrv,lib}

\end{document}